\documentclass{WileyMSP-template}
\usepackage{xcolor}
\usepackage[colorlinks]{hyperref}
\usepackage{siunitx}
\usepackage{amsmath}
\usepackage{booktabs}

\usepackage{microtype}
\usepackage{ragged2e}

\microtypesetup{
    expansion=true,
    protrusion=true,
    tracking=true,
    kerning=true,
    spacing=true
}

\RaggedRight
\hypersetup{
    colorlinks=true,
    linkcolor=blue,
    urlcolor=blue,
    citecolor=blue,
}
\begin{document}

\pagestyle{fancy}
\rhead{}

\title{\textbf{Bridging Precision and Scalability in Van der Waals Assembly Engineering via Lens-Enhanced Optical Transfer}}

\maketitle

% Author: Please give full first and last names for authors and include * after the name of all corresponding authors

\author{Muhammad Hassan Shaikh*},
\author{Alexander Hutchinson},
\author{Collin Maurtua},
\author{Sashi Nepal},
\author{Kenji Watanabe},
\author{Takashi Taniguchi},
\author{Luke N. Holtzman},
\author{Katayun Barmak},
\author{James Hone},
\author{John Q. Xiao}, and
\author{Chitraleema Chakraborty*}.

% Dedication

%\dedication{Optional dedication here. If no dedication is required, please leave blank}

% Affiliations: Please provide adacemic titles (Prof. or Dr.) for all authors where applicable, and include an institutional email address for all corresponding authors
\begin{affiliations}
M. H. Shaikh, A. Hutchinson, S. Nepal, Dr. J. Q. Xiao, Dr. C. Chakraborty\\
Department of Physics, University of Delaware, Newark, Delaware 19716, USA.\\
Email: mhshaikh@udel.edu,  cchakrab@udel.edu\\
Phone: +1(302) 831-3251

A. Hutchinson, C. Maurtua, Dr. C. Chakraborty\\
Department of Materials Science and Engineering, University of Delaware, Newark, Delaware 19716, USA.

Dr. K. Watanabe, Dr. T. Taniguchi\\
National Institute for Materials Science (NIMS), Tsukuba 305-0047, Japan.

L.N. Holtzman, Dr. K. Barmak\\
Department of Applied Physics and Applied Mathematics, Columbia University, New York, NY 10027, USA.

Dr. J. Hone\\
Department of Mechanical Engineering, Columbia University, New York, NY 10027, USA.

Dr. J. Q. Xiao, Dr. C. Chakraborty\\
Quantum Science and Engineering Program, University of Delaware, Newark, Delaware 19716, USA.

\end{affiliations}

% Keywords: Please provide a minimum of three and a maximum of seven keywords, separated by commas

\keywords{2D materials, deterministic transfer, van der Waals heterostructures, single flake pickup, nanopillars, etched substrate.}

% Abstract should be written in the present tense and impersonal style (i.e., avoid we), and be at most 200 words long
\begin{abstract}
\justifying{
Two-dimensional (2D) materials hold immense promise for next-generation electronics and quantum technologies. However, their full potential has been hindered by the lack of scalable transfer techniques that can simultaneously enable high-precision, deterministic placement and enhance imaging quality to ensure accurate transfer by both human and automated methods. Here, we present a room-temperature transfer method integrating an optical-grade N-BK7 hemispherical lens with a polydimethylsiloxane (PDMS) stamp system, resolving the fundamental trade-off between transfer precision and optical resolution. Our technique achieves three key advances while eliminating any thermal processing: (1) $34\%$ improvement in imaging resolution through aberration correction,  (2) $>95\%$ transfer success rates at $6~\mu\text{m}\,\text{s}^{-1}$ stamp releasing speed, and (3) universal compatibility with diverse architectures, including patterned electrodes, etched substrates, and nanopillar arrays. Our method achieves the placement accuracy as low as $10~\mu\mathrm{m}$  and is fully compatible with motorized staging. This enables the selective pickup of target flakes and effectively eliminates non-target material, which can occupy valuable space or lead to electrical shorts in pre-patterned fabricated devices, establishing a transformative platform for scalable production of van der Waals heterostructures. This advance bridges the critical gap between laboratory research and industrial-scale manufacturing of 2D material devices.}

\end{abstract}

% Text: Please use section headings and subheadings as specified below. For communications, all section headings apart from Experimental Section should be removed
% Please make the first reference to a display item bold: \textbf{Figure 1}
% Do not abbreviate Figure, Equation, etc.; display items are always singular, i.e., Figure 1 and 2.
% Equations are always singular, i.e., Equation 1 and 2, and should be inserted using the {equation} environment, not as graphics
% Please do not use footnotes in the text, additional information can be added to the Reference list.

\section{Introduction}
\justifying {Traditional 2D materials such as graphene have been successfully scaled using molecular beam epitaxy (MBE) on compatible substrates \cite{lopes_mbe_2019,maurtua_molecular_2024}. However, many other technologically important 2D materials are still primarily obtained through bulk growth methods followed by exfoliation and transfer. For example, certain 2D semiconductors grown via the two-step flux technique \cite{liu_two-step_2023} represent the state of the art in low-defect-density materials. These materials are known for generating the high-purity single-photon quantum emitters\cite{wu_ultrahigh-purity_2025} required for advanced quantum applications such as secure communication and computing\cite{couteau_applications_2023}; however, they are currently only produced in bulk form, which necessitates exfoliation and transfer to the desired substrates. To achieve this, reliable transfer methods are required that are capable of precise placement onto pre-patterned circuits, whether performed manually or through automated processes \cite{zhao_automated_2025,masubuchi_deep-learning-based_2020}. This demands both high precision and superior imaging quality.

To date, numerous transfer techniques have been explored \cite{dong_toward_2024,schranghamer_review_2021}, yet most lack deterministic single-flake transfer capability. This limitation stems from the large contact region of traditional flat stamps. During the pickup process, such stamps inevitably pick up not only the target 2D material but also the unwanted flakes surrounding it from the exfoliation of the bulk source. The transfer of these extraneous flakes to foundry-manufactured pre-patterned devices is highly problematic for scalable electronics and optoelectronics, as they occupy valuable space and can lead to electrical shorting. Therefore, achieving deterministic single-flake pickup and transfer remains a major bottleneck for scalable 2D device integration.

A recent advancement, the polyvinyl chloride (PVC)-stamp/PDMS dome-assisted technique, improves transfer reliability by employing a hemispherical geometry to minimize contact area and reduce contamination \cite{onodera_all-dry_2022,onodera_dry_2024,wakafuji_3d_2020}. Despite these developments, a critical challenge has been largely overlooked: the inherent trade-off between transfer determinism and imaging quality. While PDMS dome techniques enhance precision, they introduce chromatic aberrations that degrade optical resolution, which is a fundamental limitation for scalable robotic production \cite{zhao_automated_2025} and machine learning-based automation \cite{masubuchi_deep-learning-based_2020}. Furthermore, common process requirements like heating, used to improve adhesion, introduce additional problems such as interfacial residue \cite{liu_annealing_2020,jain_minimizing_2018}. Collectively, these unresolved challenges in visualization and material integrity form a critical barrier to automated, high-throughput manufacturing of 2D devices.

In this study, we present a facile single-flake deterministic transfer technique by integrating an N-BK7 \cite{noauthor_mse_nodate} half-ball lens as a hemispherical solid immersion lens (SIL) with the PDMS stamp system. Our approach achieves three key advances: (1) enhanced imaging resolution by $\sim$34\% through aberration correction, enabling real-time process monitoring; (2) high-yield ($>95\%$ success rate) deterministic transfer at $6~\mu\text{m}\,\text{s}^{-1}$ stamp release speed via motorized staging with the placement accuracy as low as $10~\mu\mathrm{m}$ at room temperature. This eliminates the need for heating and (3) universal compatibility with diverse substrates including patterned electrodes, etched substrates, and nanopillar arrays.

By combining the contamination-free advantages of PDMS stamps \cite{jain_minimizing_2018} with optical-grade lens integration, we resolve the long-standing trade-off between determinism and resolution, which enables the selective pickup of target flakes with high precision. This effectively eliminates non-target material that can occupy valuable space or lead to electrical shorts in pre-patterned fabricated devices. Our method establishes a robust platform for automated, large-scale production of 2D heterostructures, which opens new opportunities in applications ranging from nanoelectronics to quantum sensing and beyond.

\section{Results and discussion}

\begin{figure}[!ht]
    \centering
\includegraphics[width=0.7\textwidth]{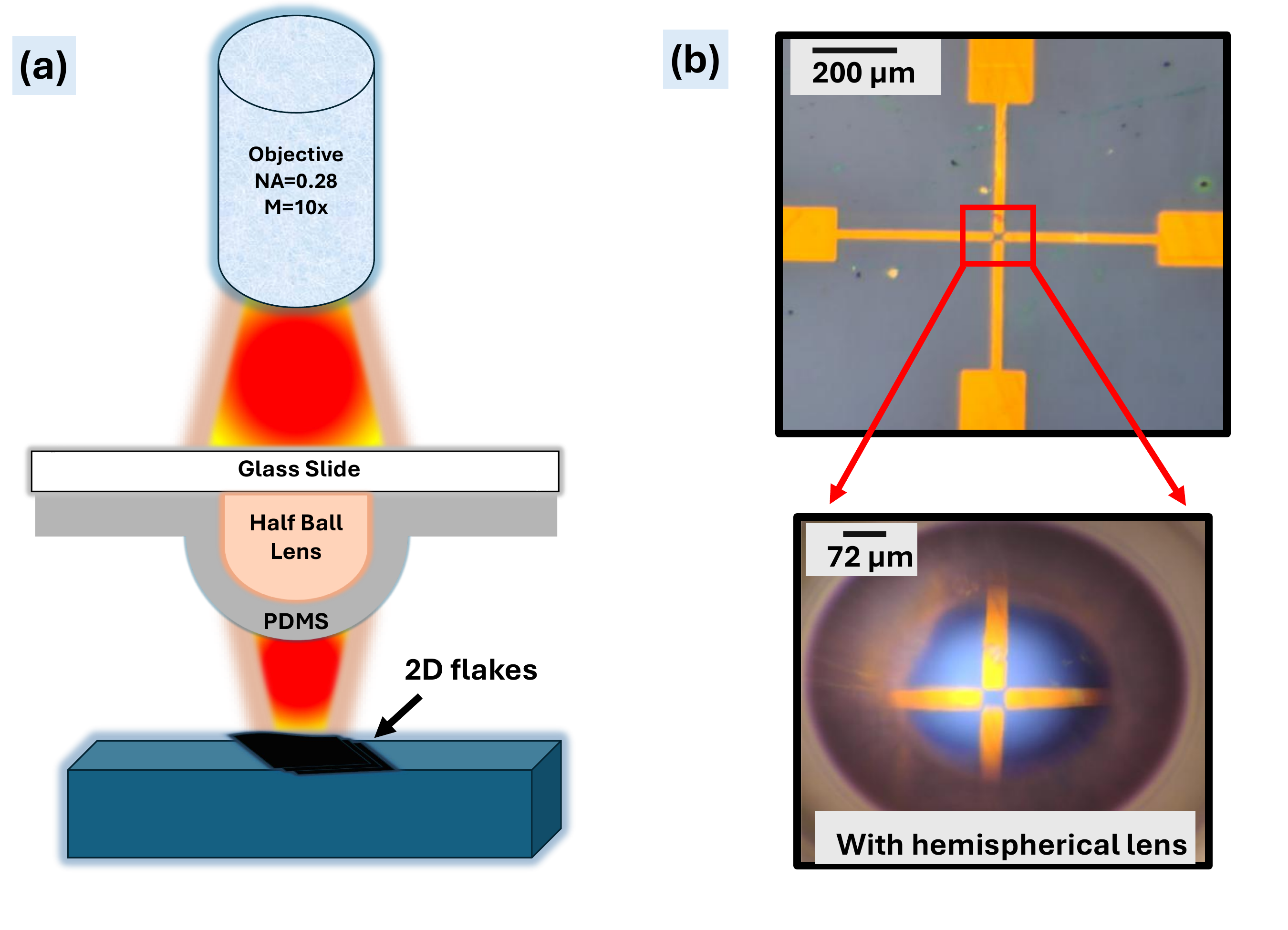}
    \caption{(a) Schematic of a transfer technique using a hemispherical lens. (b) Top panel: Microscope image of an electrode substrate taken with a 10× objective (NA = 0.28). Bottom panel: Microscope image under the same configuration, but with the addition of a hemispherical lens, increases magnification by a factor of \textit{n}.} 
\end{figure}

We begin by demonstrating the technique's capability for targeted single-flake pickup and transfer using a PDMS-based stamp system. Figure~1 (a) illustrates our transfer setup, which incorporates a half-ball hemispherical lens mounted on a glass slide with a PDMS stamp positioned atop the lens. 

The optical assembly consists of a $3~mm$ diameter half-ball lens (N-BK7, MSE Supplies\cite{noauthor_mse_nodate}) affixed to a glass substrate using UV-curable optical adhesive (Thor labs\cite{noauthor_thorlabs_nodate}). This adhesive was selected for its high transparency and minimal optical distortion properties, which ensure optimal imaging performance during the transfer process. Details regarding the stamp preparation are explained in the method section.

Figure~1(b) presents a direct comparison of optical images of an electrode-patterned substrate acquired with (bottom) and without (top) the hemispherical lens. For a transfer process that relies on a physical stamp, the working distance of the objective is a major constraint. The lens provides a solution by delivering two key advantages \cite{mansfield_solid_1990} critical for the stamp-based transfer process: (1) a significant enhancement of image quality through aberration reduction, and (2) increased optical magnification by a factor of $\sim 1.52$ (refractive index ($n$) of N-BK7 lens\cite{polyanskiy_refractiveindexinfo_2024,noauthor_mse_nodate}) for precise flake identification and positioning. This means we can achieve the precision required for deterministic transfer while retaining the long working distance necessary to physically accommodate the stamp arm.

 For instance, achieving the necessary precision requires a $100\times$ objective, but its short working distance of 6 mm \cite{noauthor_mitutoyo_nodate} does not allow the translational freedom for a stamp holder (4 mm thickness) required for the transfer process. By using a solid immersion lens (SIL) with a $50\times$ objective, which has a much longer working distance of 13 mm \cite{noauthor_mitutoyo_nodate}, we can effectively increase the magnification to $\sim76\times$. This approach provides the high resolution needed while maintaining the physical space for the stamp assembly.

\subsection{Enhancement of numerical aperture and diffraction limit resolution}

The hemispherical lens functions as a SIL, a tool commonly employed in quantum dot studies~\cite{trojak_combined_2018} and optical memory research~\cite{ mansfield_high-numerical-aperture_1993} to enhance light collection efficiency. To demonstrate this enhancement, we performed optical ray-tracing simulations comparing systems with and without the hemispherical lens (Figure~2(a) and (b)). Our simulations reveal significantly improved light collection efficiency at the detector when incorporating the hemispherical lens in the optical path (Figure~2(b)). The lens improves imaging resolution through three key mechanisms: (1) increasing the effective numerical aperture (NA) and magnification, (2) reducing spherical aberrations, and (3) enhancing light concentration~\cite{mansfield_solid_1990,mansfield_high-numerical-aperture_1993}.
%Second figure
\begin{figure}[!ht]
    \centering
    \includegraphics[width=0.7\textwidth]{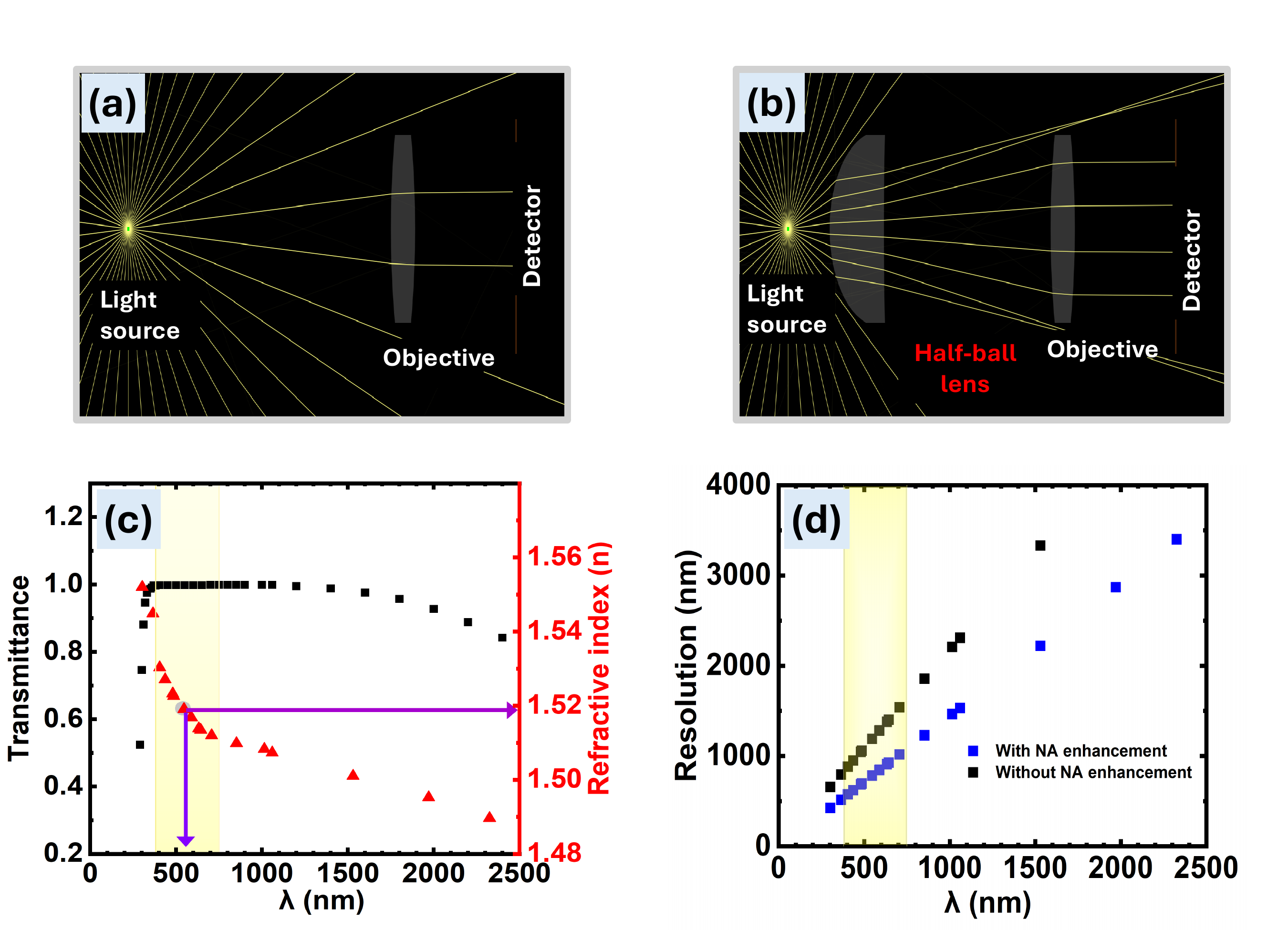}
    \caption{(a) Ray diagram of conventional direct illumination setup and (b) modified setup with a hemispherical lens. The hemispherical lens enhances imaging resolution by increasing the effective NA, reducing spherical aberrations, and improving light concentration. (c) Transmittance and refractive index of an N-BK7 ball lens across wavelengths; the yellow region highlights the visible spectrum, and the purple marker indicates the wavelength that is close to the center of the visible spectrum used for diffraction limit resolution calculations in the main text. (d) Diffraction limit resolution as a function of wavelength, comparing systems with (blue squares) and without (black) NA enhancement. The yellow region again denotes the visible spectrum.}
\end{figure}

The image quality of a microscope is fundamentally characterized by its diffraction limit, which represents the minimum resolvable distance between two points. A smaller diffraction limit corresponds to higher resolution and better image quality. Later in this study, we present detailed calculations of the diffraction limit for systems both with (exhibiting increased NA) and without the hemispherical lens
analyzed as a function of wavelength. Furthermore, we provide a comparative analysis of the N-BK7 hemispherical lens against alternative systems such as sapphire, fused silica, and PDMS domes. These calculations highlight the distinct advantages of using hemispherical lenses in 2D material transfer techniques regarding image resolution enhancement.

We begin by calculating the diffraction limit of our system without a hemispherical lens. For a microscope with incoherent illumination and a circular aperture, the diffraction limit is given by \cite{Born1999}:
\begin{align}
d &= \frac{0.61\lambda}{\text{NA}} \label{eq:diffraction_limit} \\
\intertext{where $d$ represents the diffraction limit, NA denotes the numerical aperture of the objective, and $\lambda$ is the wavelength of light.}
d &= \frac{0.61 \times \SI{546}{\nano\meter}}{0.28} \nonumber \\
d &\approx \SI{1190}{\nano\meter} \label{eq:diffraction_limit_without_SIL}
\end{align}

Equation \eqref{eq:diffraction_limit_without_SIL} provides the diffraction limit without a hemispherical lens. Our transfer technique employs white light illumination. For the calculations, we use the center wavelength of the visible spectrum (approximately \SI{546}{\nano\meter}).

Next, we calculate the diffraction limit with NA enhancement due to the hemispherical lens. The effective NA of the system scales linearly with the $n$ of the hemispherical lens \cite{mansfield_high-numerical-aperture_1993, mansfield_solid_1990}:
\begin{align}
\text{NA}_{\text{effective}} &= \text{NA} \times n \label{eq:NA_eff}
\end{align}

Since $n$ is wavelength-dependent, we first plot the transmission and refractive index as functions of wavelength (Figure 2(c)) using data provided by MSE Supplies \cite{noauthor_mse_nodate}. For the center wavelength of the visible spectrum ($\SI{546}{\nano\meter}$), $n = 1.519$. We obtain an effective NA of:
\begin{align}
\text{NA}_{\text{effective}} &= 0.28 \times 1.519 \approx 0.425 \label{eq:effective_NA_value}
\end{align}

The enhanced resolution is then calculated using Equation \eqref{eq:diffraction_limit}:
\begin{align}
d_\text{enhanced} &= \frac{0.61\lambda}{\text{NA}_\text{effective}} \label{eq:diffraction_limit_enhanced} \\[6pt]
&= \frac{0.61 \times \SI{546}{\nano\meter}}{0.4253} \nonumber \\
d_\text{enhanced} &\approx \SI{783}{\nano\meter} \label{eq:diffraction_limit_with_SIL}
\end{align}

The resolution improvement factor due to the hemispherical lens is:
\begin{align}
\text{Improvement} &= \left(\frac{d - d_{\text{enhanced}}}{d}\right) \times 100\% \\
&= \left(\frac{\SI{1190}{\nano\meter} - \SI{783}{\nano\meter}}{\SI{1190}{\nano\meter}}\right) \times 100\% \approx 34\%
\end{align}

This $\approx 34\%$ enhancement in resolution enables more accurate deterministic transfer of 2D flakes. Figure 2(d) further illustrates the wavelength-dependent resolution of our transfer setup, comparing systems with and without the hemispherical lens with a particular emphasis on the visible spectrum (highlighted in yellow). This analysis provides comprehensive insight into the wavelength dependence of the diffraction limit in our system.

To systematically evaluate lens performance, we calculated the NA$_{effective}$ and diffraction-limited resolution for various candidate materials in our deterministic transfer system (Table~\ref{tab:materials}). Our comparative analysis revealed that while a sapphire-based hemispherical lens could provide further improvement in diffraction-limited resolution compared to the N-BK7 half-ball lens but this enhancement comes at the cost of increased dispersion, resulting in an increase of chromatic aberration. 

After careful consideration of this resolution-dispersion trade-off, we selected the N-BK7 lens as our optimal solution, as it offers the best balance between imaging resolution and minimal chromatic aberration. This choice ensures both high precision in flake positioning and reliable optical monitoring throughout the transfer process.

\begin{table}[h]
\centering
\caption{\textbf{Optical properties of hemispherical lens materials at $\lambda = \SI{546}{\nano\meter}$}}
\label{tab:materials}
{\footnotesize
\begin{tabular}{@{}lcccccc@{}}
\toprule
\textbf{Material} & \textbf{n} & \textbf{NA} & \textbf{Res.}  & \textbf{Disp.} &  \\
 & & \textbf{eff} & (nm)  & \textbf{(\si{\per\nano\meter})} \\
\midrule
N-BK7\cite{polyanskiy_refractiveindexinfo_2024,noauthor_mse_nodate} & 1.519 & 0.425 & 783  & 51.38  \\
Sapphire\cite{polyanskiy_refractiveindexinfo_2024} & 1.770 & 0.496 & 672  & 67.69 \\
Fused Silica\cite{polyanskiy_refractiveindexinfo_2024} & 1.460 & 0.409 & 814  & 43.04\\
PDMS dome\cite{polyanskiy_refractiveindexinfo_2024} & 1.4326 & 0.401 & 830  & 62.41 \\
\bottomrule
\end{tabular}
}
\end{table}

\subsection{Transfer Tests on Patterned Substrates}

%Third figure
\begin{figure}[!ht]
    \centering
    \includegraphics[width=0.95\textwidth]{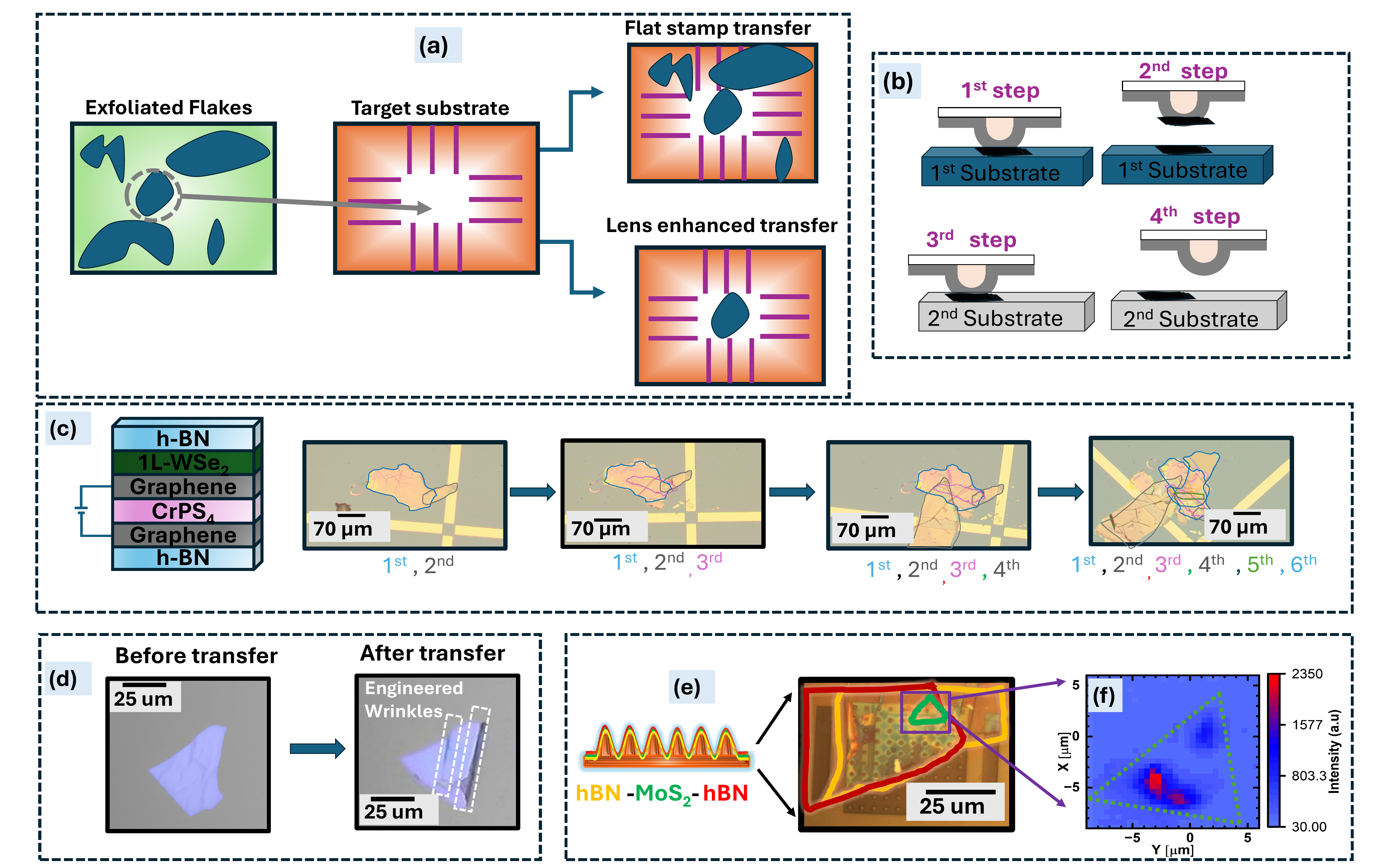}
    \caption{(a) Comparison of the transfer mechanics using a flat stamp versus a hemispherical lens stamp. (b) Schematic of the layer-by-layer dry transfer process for van der Waals heterostructures.  (c) Optical micrograph of a fully fabricated six-layer gated heterostructure (h-BN/Gr/CrPS$_4$/Gr/WSe$_2$/h-BN), showcasing precise alignment. (d) Optical images of an h-BN flake before and after transfer, demonstrating the deterministic engineering of a wrinkle. (e) Left: Schematic of an encapsulated heterostructures (1L-MoS$_2$ between h-BN layers) on a nanopillars-patterned substrate (700 nm diameter). Right: Optical micrograph of the fabricated heterostructures on the nanopillars array; yellow/red lines denote top/bottom h-BN layers, and green lines mark 1L-MoS$_2$. (f) Photoluminescence (PL) intensity map of the 1L-MoS$_2$ region from the device in (e). Bright spots are from top of the pillars.}
\end{figure}

The properties of 2D materials can be tuned and engineered through various mechanisms \cite{manzeli_2d_2017,chakraborty_voltage-controlled_2015,shaikh_magnetic_2025,chakraborty_flatland_2024,zhong_layer-resolved_2020,parto_defect_2021,mukherjee_observation_2020,luo_exciton_2020,yang_revealing_2023}: (1) creation of single-photon emitters via nanopillars \cite{mukherjee_observation_2020}, (2) control of emitter optical transition energies through gate-voltage modulation \cite{chakraborty2017quantum}, (3) gate-tunable magnon frequencies in 2D antiferromagnetic materials \cite{zhang_gate-tunable_2020}, and (4) coupling of quantum light sources to etched photonic integrated circuits \cite{peyskens_integration_2019}. The fabrication of these advanced devices requires a highly efficient deterministic transfer process.

Following our quantitative analysis of image quality improvements presented earlier, we now demonstrate the universal compatibility of our transfer technique. A key advantage of our deterministic dry transfer method is its selective pickup capability, which allows us to target specific material flakes while leaving unwanted bulk material behind (Figure 3(a)). This is crucial for working with pre-patterned substrates containing electronic or optical components, as it preserves usable areas for subsequent processing or transfer steps. We have successfully performed transfer tests across diverse substrate architectures, including patterned electrodes, nanopillar arrays, and etched substrates. This is explained in detail in the following sections.

We began by fabricating a gated heterostructure of air-stable anti-ferromagnet chromium thiophosphate (CrPS$_4$) and monolayer tungsten diselenide (WSe$_2$). The WSe$_2$ was exfoliated from a bulk crystal grown via the two-step flux technique \cite{liu_two-step_2023}, which is known to increase the purity of quantum emitters\cite{wu_ultrahigh-purity_2025}. To protect the device from environmental degradation, the entire heterostructure was encapsulated in hexagonal boron nitride (h-BN). This architecture provided an excellent platform for investigating spin-polarized charge transfer from quantum emitters under various electrical doping conditions \cite{shaikh_magnetic_2025,chakraborty_flatland_2024}.

Figure 3(b) illustrates the key fabrication steps that utilized a hemispherical lens and a PDMS stamp. The process involved picking up individual exfoliated flakes from a PDMS substrate with the stamp, followed by their precise transfer and stacking onto SiO$_2$/Si substrates with pre-patterned electrodes. The final heterostructure configuration, shown in Figure 3(c), was h-BN/graphene/CrPS$_4$/graphene/1L-WSe$_2$/h-BN.

We successfully isolated a single flake when the minimum separation between flakes was $\geq $10 $\mu m$ which is comparable to the previously observed contact region of ($\sim10- 100~\mu m$) using PVC/PDMS dome-based transfer technique \cite{wakafuji_3d_2020}. The pick-up and transfer of one layer at a time provided better control in aligning layers with each other. We used an h-BN flake to pick up the 1L-WSe$_2$, which minimized wrinkle formation. The hemispherical lens-assisted PDMS transfer method proved to be highly deterministic, as demonstrated by the successful fabrication of this complex six-layer heterostructure in Figure~3(c). An example of single-flake h-BN pickup and transfer using the motorized stage is provided in the supplementary video. The optimal stamp releasing speed for sample fabrication was found to be $6~\mu\text{m}\,\text{s}^{-1}$ with a $>95\%$ success rate.

After successful preparation of the six-layer heterostructure, we further validated our transfer technique by fabricating strain-tunable devices. Tightly bound excitons in two-dimensional transition metal dichalcogenides (2D-TMDCs) enable single-photon emitters\cite{parto_defect_2021, mukherjee_observation_2020} and engineered nanowires provide crucial photonic functionality for quantum circuits\cite{mimona_nanowires_2024}. Effectively utilizing both of these low-dimensional systems requires strain engineering, a technique that modulates electronic and optical properties by creating potential energy wells where the local band gap is minimized. This quantum confinement of carriers, achieved through localized strain fields, is essential for generating reliable quantum emitters and tailoring light-matter interactions in nano-scale devices. \cite{chakraborty_voltage-controlled_2015, cho_spatial_2023, castellanos-gomez_local_2013, quereda_strong_2016,conley_bandgap_2013,parto_defect_2021, mukherjee_observation_2020}. 

The most common conventional approaches to creating such quantum emitters and nano-scale devices rely on applying localized strain via nanopillars \cite{parto_defect_2021, mukherjee_observation_2020} or through the use of stochastic wrinkle formation\cite{chakraborty_voltage-controlled_2015, cho_spatial_2023, castellanos-gomez_local_2013, quereda_strong_2016,conley_bandgap_2013}.
In particular, wrinkles are desirable because they naturally generate a periodic profile of nonhomogeneous strain (alternating tensile and compressive stress) which modulates the electronic band gap and can result in the creation of quantum-confined structures\cite{quereda_strong_2016}. However, generating these wrinkles deterministically has been a major challenge, as the required compression and stretching of a 2D material on a polymer substrate leads to an inherently random spatial distribution of the critical strain profile.\cite{cho_spatial_2023, castellanos-gomez_local_2013, quereda_strong_2016,conley_bandgap_2013}

To overcome this bottleneck for scalable device fabrication, we introduce a novel 1D strain engineering technique via controlled and deterministic wrinkle-formation. This is achieved during the pickup process from a PDMS substrate using a PDMS stamp: a slight lateral motion (in the $x$ or $y$ direction) of the substrate while in contact with the hemispherical lens induces a wrinkle perpendicular to the direction of the motion (Figure 3(d)). This method enables the deterministic placement of 2D material with wrinkles at desired locations on pre-patterned devices. Furthermore, this controlled lateral motion offers a secondary benefit by significantly enhancing the pick-up efficiency, achieving values greater than $98\%$. 

Following the successful deterministic wrinkle fabrication, we further validated the versatility of our transfer technique by constructing an encapsulated heterostructures of monolayer MoS$_2$ on nanopillars for localized strain application (Figure~3(e) and (f)). While localized strain engineering is a well-established method for creating quantum emitters deterministically \cite{parto_defect_2021}, fabricating complex heterostructures on nanopillars remains challenging due to the limited contact area on top of nanopillars. Previous methods, such as polycarbonate-assisted (PC) transfer \cite{mukherjee_observation_2020}, require chloroform and isopropanol treatment to remove the polymer, which introduces potential chemical contamination; in contrast, our dry-transfer technique successfully produced clean, encapsulated MoS$_2$ heterostructure on nanopillars without any chemical processing, thereby eliminating this contamination risk entirely. An optical micrograph of the resulting device is shown in Figure~3(e). Photoluminescence (PL) mapping confirmed that the PL from monolayer regions is preserved within this heterostructure after transfer (Figure~3(f)), demonstrating the effectiveness of our contamination-free approach. This deterministic dry transfer technique overcomes the prevalent issues of residue and impurity introduction common to conventional wet-transfer methods\cite{schranghamer_review_2021}.

%Fourth figure
\begin{figure}[!ht]
    \centering
    \includegraphics[width=0.8\textwidth]{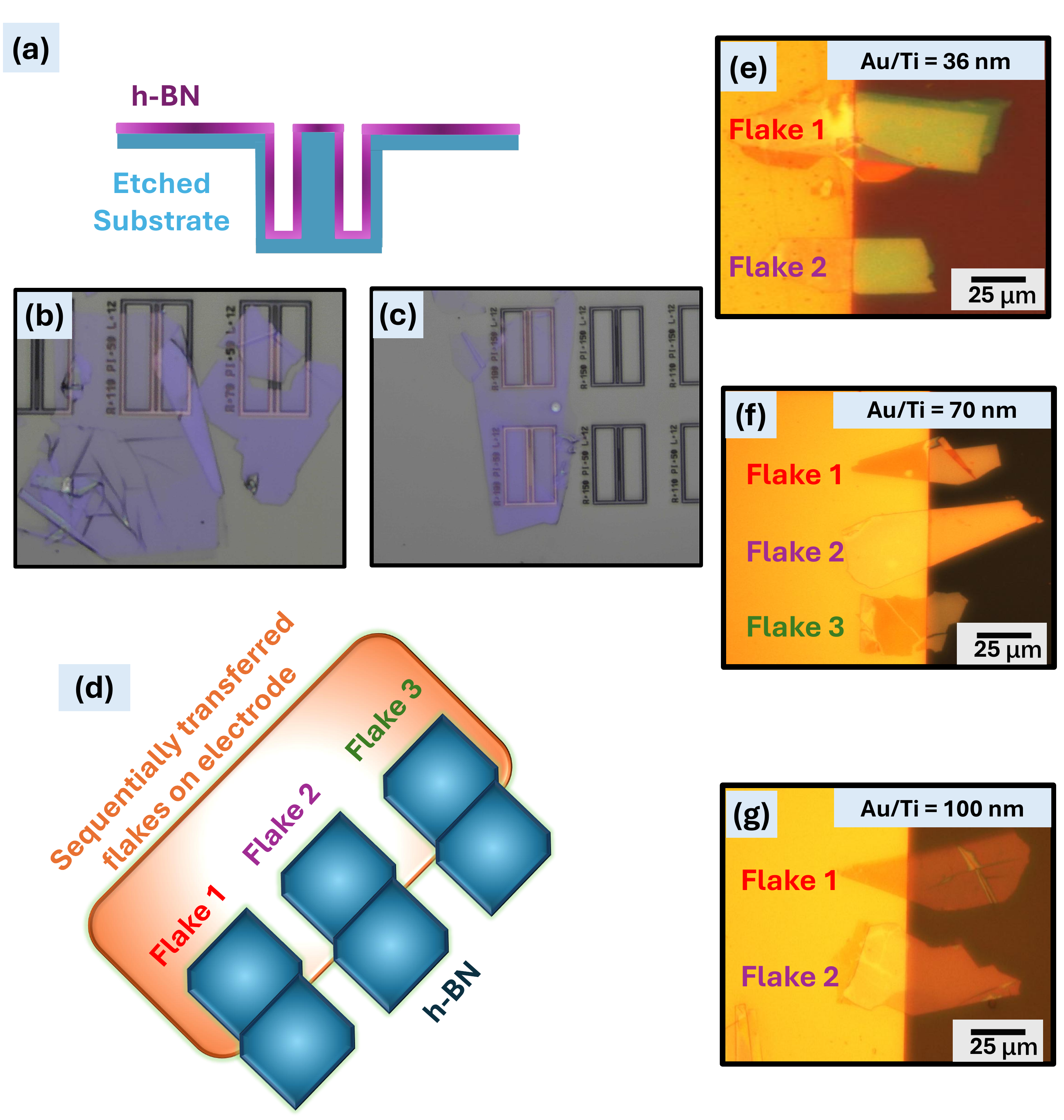}
    \caption{ 
        (c) Schematic of the central region of a rectangular etched surface (from (b) and (c)) illustrating the flake transfer mechanism. (b) Optical image of a sequentially transferred h-BN flake on an etched substrate, demonstrating controlled transfer onto individual etched surfaces. 
        (c) Optical image of a large h-BN flake transferred across two etched surfaces.
        (d) Schematic of a sequentially transferred h-BN flakes atop the electrodes in (e--g).
        (e--g) Optical images of sequentially transferred h-BN flakes on electrodes with different thicknesses,  with the placement accuracy as low as $10~\mu\mathrm{m}$. 
         }
\end{figure}

After preparing an encapsulated heterostructure on nanopillar arrays, we further tested our transfer technique by transferring h-BN flakes onto a complex etched substrate. Figure~4(a) shows the schematic of the etched substrate, which features a pillar-like structure in the center flanked by etched regions on both sides. We first examined whether sequential transfer of h-BN flakes onto each etched region was possible. As shown in Figure~4(b), we successfully transferred two h-BN flakes sequentially onto the etched substrate.

To further validate the technique for etched surfaces, we transferred a single large h-BN flake covering both etched regions (see Figure~4(c)). Our comprehensive testing across various complex substrate structures demonstrates that the transfer technique is highly efficient and universally compatible with different substrate types. The technique not only provides superior image quality but also achieves high determinism in creating layered heterostructure as evidenced by: (1) the six-layer heterostructure in Figure~3(c), and (2) the encapsulated heterostructure shown in Figure~3(e) and 3(f).

After testing the universal compatibility of our technique, we examined the minimum achievable separation between transferred flakes without overlap. Figure~4(d) shows the test architecture where we transferred h-BN flakes sequentially in close proximity on a single electrode. We also controlled the orientation of transferred flakes by adjusting the substrate with a rotation mount. This allowed us to align the flakes parallel to each other on the electrode, enabling more accurate spacing measurements. This control could also enable the fabrication of twisted heterostructures. 

We tested electrodes with three different Au/Ti thicknesses: 36 nm, 70 nm, and 100 nm. We achieved the placement accuracy of h-BN flake as low as $10~\mu\mathrm{m}$, as shown in Figs.~4(e--g), regardless of electrode thickness. The separation distance achieved using PDMS in this study is significantly smaller than the previously observed separation ($\sim20~\mu m$) achieved using a PDMS stamp \cite{patil_highly_2022}. These results further support the determinism and scalability of our transfer technique.

To test the compatibility of our transfer technique with other commonly used stamps, we successfully performed transfers using a PVC stamp mounted on the N-BK7 hemispherical lens. This stamp requires heating for the pickup and release processes. The successful use of this alternative stamp demonstrates the universal compatibility of the hemispherical lens approach and suggests it can be integrated to enhance the image quality and precision of existing transfer techniques.

\section{Conclusion}
We have demonstrated a robust room-temperature transfer technique for 2D materials that combines an N-BK7 hemispherical lens with a PDMS stamp system. This technique achieves both high determinism and superior imaging quality that enables the selective pickup of target flakes. Furthermore, our method effectively eliminates non-target material that can occupy valuable space or lead to electrical shorts in a pre-patterned fabricated device. Our method resolves the critical trade-off between transfer precision and optical resolution that has limited previous approaches, while eliminating the need for thermal processing that can introduce polymer residues\cite{liu_annealing_2020,jain_minimizing_2018}. The technique achieves $>95\%$ transfer success rates at an optimized stamp release speed of $6~\mu\text{m}\,\text{s}^{-1}$ along with a $34\%$ improvement in imaging resolution through aberration correction.

These advances establish our technique as a versatile platform for scalable production of 2D material devices. By simultaneously addressing the challenges of determinism, imaging quality, and process scalability, this work opens new pathways for both fundamental studies and industrial applications of 2D materials from quantum optoelectronics to large-scale integrated nano-devices. The method's compatibility with motorized staging further underscores its potential for high-throughput manufacturing of van der Waals heterostructures.

% Experimental section

\section{Methods}
\subsection{Preparation of a Glass Slide with Hemispherical Lens}

An N-BK7 half-ball lens (MSE Supplies)\cite{noauthor_mse_nodate} served as our hemispherical lens. We mounted the lens onto a glass slide using UV-curable optical adhesive (NOA81, Thor labs)\cite{noauthor_thorlabs_nodate}. To ensure optimal adhesion between the glass slide and lens, we exposed the assembly to UV light overnight. Following preparation, we cleaned the glass slide thoroughly with lens tissue.

\subsection{Preparation of PDMS Stamp}

We prepared the PDMS stamp by cutting a PDMS gel film into square pieces and placing them onto the hemispherical lens. The stamp was secured using Scotch tape with careful attention to ensure a wrinkle-free, smooth surface on the lens for optimal transfer performance.

\section{Acknowledgment}
This research was partially supported by the National Science Foundation (NSF) through the University of Delaware Materials Research Science and Engineering Center (MRSEC) DMR-2011824 Seed Award program. M.H.S., C.M., and C.C. acknowledge partial support by the  NSF Award OIA-2217786. S.N. and J.Q.X. want to acknowledge support from NSF DMR-2203829 and from the University of Delaware Research Foundation (UDRF)-22A01523. h-BN crystal was grown by K.W. and T.T. Flux TMD crystal was grown by L.N.H., K.B, and J.H., which was supported by the NSF MRSEC program at Columbia University through the Center for Precision-Assembled Quantum Materials, NSF grant no. DMR-2011738. The authors thank Xi Wang from the Department of Materials Science and Engineering, University of Delaware, for providing access to their room temperature PL and Raman measurement setup. The authors thank Yi Ji from the Department of Physics and Astronomy, University of Delaware, for providing access to their optical microscope.

\section{Conflict of Interest}
The provisional patent for this work has been filed, and the patent application is in process.

\section{Data Availability Statement}
The data that support the findings of this study are available from the corresponding author upon reasonable request.
}\vspace{10 pt}

\bibliographystyle{MSP}
\bibliography{reference}

\end{document}